\documentclass[aps,prl,twocolumn,superscriptaddress,reprint,longbibliography,floatfix]{revtex4-2}
\usepackage{graphicx}
\usepackage{amssymb, amsmath}
\usepackage{booktabs}
\usepackage[usenames]{color}
\usepackage{bm}
\usepackage{multirow}
\usepackage{dcolumn}
\usepackage{hyperref}
\usepackage{enumerate}
\usepackage[mathlines]{lineno}
\usepackage[]{mdframed}
\usepackage[normalem]{ulem}
\usepackage{orcidlink}
\hypersetup{
    colorlinks=true,
    linkcolor=blue,
    filecolor=gray,      
    urlcolor=blue,
    citecolor=blue,
}

\begin{document}

\title{A compact physical representation for learning the Kohn-Sham potential}

\newcommand{\thuphy}{State Key Laboratory of Low Dimensional Quantum Physics and Department of Physics, Tsinghua University, Beijing, 100084, China}
\newcommand{\thuias}{Chen-Ning Yang Institute for Advanced Study, Tsinghua University, Beijing, 100084, China}
\newcommand{\fscqi}{Frontier Science Center for Quantum Information, Beijing, 100084, China}
\newcommand{\buaa}{School of Materials Science and Engineering, Beihang University, Beijing 100191, China}
\newcommand{\szlab}{Suzhou National Laboratory, Suzhou 215123, China}
\affiliation{\thuphy} 
\affiliation{\thuias} 
\affiliation{\fscqi}
\affiliation{\buaa}
\affiliation{\szlab}

\author{Jialin~\surname{Li}
\orcidlink{0009-0009-1668-7701}}
\thanks{These authors contributed equally to this work.}
\affiliation{\thuphy}

\author{Zechen~\surname{Tang}
\orcidlink{0009-0003-1916-5622}}
\thanks{These authors contributed equally to this work.}
\affiliation{\thuphy}

\author{Yang~\surname{Li}
\orcidlink{0000-0002-1639-9218}}
\thanks{These authors contributed equally to this work.}
\affiliation{\thuphy}

\author{Yuxiang~\surname{Wang}
\orcidlink{0009-0005-6094-5318}}
\affiliation{\thuphy}
\affiliation{\thuias}

\author{Boheng~\surname{Zhao}
\orcidlink{0009-0005-5267-8459}}
\affiliation{\thuphy}

\author{Honggeng~\surname{Tao}
\orcidlink{0000-0001-7580-9275}}
\affiliation{\thuphy}

\author{Zixu~\surname{Wang}~
\orcidlink{0009-0006-0052-739X}}
\affiliation{\thuphy}

\author{Ruijie~\surname{Xue}
\orcidlink{0009-0002-3733-3952}}
\affiliation{\thuphy}

\author{Qiyu~\surname{Zeng}
\orcidlink{0009-0004-2304-0213}}
\affiliation{\thuphy}

\author{Baochun~\surname{Wu}
\orcidlink{0000-0001-6661-4804}}
\affiliation{\thuphy} 
\affiliation{\szlab}

\author{Chen~\surname{Si}
\orcidlink{0000-0002-4292-4151}}
\affiliation{\buaa}
\affiliation{\szlab}

\author{Wenhui~\surname{Duan}
\orcidlink{0000-0001-9685-2547}}
\email{duanw@tsinghua.edu.cn}
\affiliation{\thuphy}
\affiliation{\thuias}
\affiliation{\fscqi}
\affiliation{\szlab}

\author{Yong~\surname{Xu}
\orcidlink{0000-0002-4844-2460}}
\email{yongxu@mail.tsinghua.edu.cn}
\affiliation{\thuphy}
\affiliation{\fscqi}
\affiliation{\szlab}

\begin{abstract}
Developing universal materials models is central to AI-driven materials discovery, yet transferable learning of electronic structures across vast chemical and structural spaces remains a major challenge. Here we introduce a compact physical representation of the Kohn-Sham potential based on the resolution-of-identity (RI) method, reducing the data size by two orders of magnitude with negligible loss of accuracy. By integrating this representation with the deep-learning density functional theory Hamiltonian (DeepH) framework, we develop DeepH-RI and demonstrate highly accurate, efficient, and transferable electronic-structure learning for both density functional theory and density functional perturbation theory. Remarkably, DeepH-RI achieves state-of-the-art prediction accuracy on a chemically diverse dataset comprising tens of thousands of structures spanning more than 20 elements, yielding a Hamiltonian mean absolute error of only 0.18 meV. These results highlight the key role of physical representation design in advancing universal materials models.
\end{abstract}
\maketitle

The integration of deep learning with first-principles electronic-structure methods, including density functional theory (DFT)~\cite{Hohenberg1964, Kohn1965} and beyond, is becoming increasingly important in physics, chemistry, and materials science, opening new opportunities for method development and materials discovery~\cite{Tang2025ncs}. 
Recent advances in deep learning of DFT Hamiltonians~\cite{deeph2022, deephe32023, Qian2026MACEH, HamGNN2023} have demonstrated the potential for developing universal materials models capable of describing diverse chemical compositions and material structures within a unified framework~\cite{Wang2024deephumm, yuan2026deep}. Nevertheless, as the chemical and structural configuration space grows exponentially with system size, the curse of dimensionality poses a formidable challenge, calling for new approaches to enhance the learning efficiency and generalizability of neural network models.

To address this challenge, most existing studies have focused on developing neural network architectures that incorporate fundamental physical principles, such as quantum nearsightedness~\cite{Kohn1996Nearsightedness, Prodan2005Nearsightedness} and symmetry equivariance~\cite{deephe32023,Wang2024deephumm,jorgensen2022equivariant}. An equally important yet relatively underexplored strategy is to exploit physical priors to simplify the representations of target quantities. For DFT Hamiltonians, direct learning of matrix elements under the atomic-orbital (AO) basis is complicated by their extrinsic orbital dependence. Alternatively, learning the more intrinsic Kohn-Sham (KS) potential avoids such dependence and can significantly improve prediction accuracy~\cite{yuan2026deep}. However, the large number of real-space grid points introduces substantial computational overhead during training and inference. Developing a representation of the KS potential that enables efficient neural-network learning is therefore crucial for overcoming this accuracy-efficiency trade-off and advancing deep-learning electronic structure methods.

In this work, we introduce a compact physical representation of the KS potential amenable to deep learning. 
Motivated by the resolution-of-identity (RI) approach widely used in electronic structure calculations~\cite{Ren2012}, we replace the conventional real-space grid representation of the KS potential with an atom-centered auxiliary basis, substantially reducing the data redundancy in the original grid-based representation.
By learning the fitting coefficients through KS potential reconstruction rather than direct coefficient regression, we develop a deep-learning resolution-of-identity approach (DeepH-RI) for DFT Hamiltonian prediction, demonstrating its capability to predict electronic-structure properties and their responses to structural perturbations.
On a diverse materials dataset, DeepH-RI achieves simultaneous improvements in prediction accuracy and inference efficiency compared with our previous grid-based KS potential learning approach~\cite{yuan2026deep}, with a Hamiltonian mean absolute error (MAE) of $0.18~\mathrm{meV}$ and a reduction in inference cost by two orders of magnitude.
These results highlight the importance of compact physical representations in simplifying electronic-structure learning, paving the way to more transferable and scalable universal materials modeling.

\begin{figure}[t]
\includegraphics[width=1.0\linewidth]{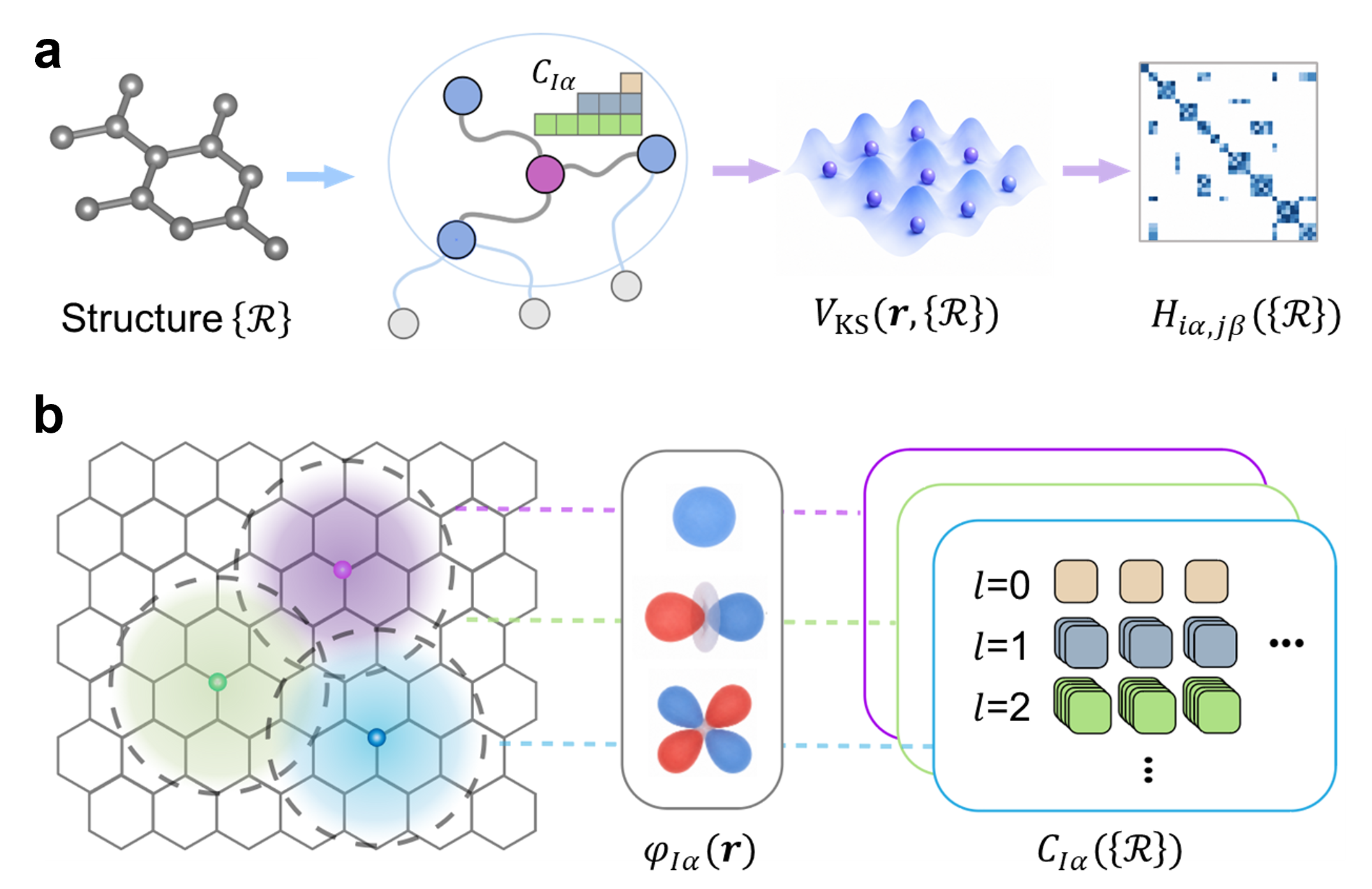}
 \caption{Resolution-of-identity (RI) representation of electronic structure in DeepH-RI.
(a) DeepH-RI data flow, in which an equivariant graph neural network maps the atomic structure $\{\mathcal{R}\}$ to atom-centered coefficients $C_{I\alpha}$ for reconstructing the KS potential $V_{\mathrm{KS}}(\mathbf{r})$ and evaluating Hamiltonian matrix elements $H_{i\alpha,j\beta}$.
(b) RI representation of the KS potential, which compresses the real-space field into $\mathrm{SO}(3)$-equivariant coefficients $C_{I\alpha}$ using localized radial functions and real spherical harmonics with angular momentum $l$.}
\label{fig1}
\end{figure}

Directly learning the KS potential in real space provides a more intrinsic description of DFT electronic structure~\cite{yuan2026deep}, which avoids the extrinsic basis dependence of AO Hamiltonians and significantly improves prediction accuracy.
However, the dense real-space grids required for computational accuracy substantially limit the efficiency of deep learning. For instance, even a system containing only a few atoms typically requires $D\sim 10^5$ grid points, increasing inference costs and requiring neural networks to learn a high-dimensional target space $\mathbb{R}^D$. 
This motivates a new representation that reduces the dimensionality of deep learning while preserving accuracy and respecting spatial locality and rotational equivariance. Here we introduce an RI representation of the KS potential based on atom-centered auxiliary basis functions:
\begin{equation}
V_{\mathrm{KS}}(\mathbf{r};\{\mathcal{R}\})
\simeq
\sum_{I\alpha}
C_{I\alpha}(\{\mathcal{R}\})
\varphi_{I\alpha}(\mathbf{r}-\mathbf{R}_I).
\end{equation}
Here $\{\mathcal{R}\}$ denotes the atomic structure and $\mathbf{R}_I$ is the position of atom $I$.
This expansion replaces the densely sampled real-space field with coefficients $C_{I\alpha}$ associated with individual atoms, reducing the representation from approximately $10^{4}$ grid values to $10^{2}$ coefficients per atom (Fig.~\ref{fig1}(b)).
To incorporate locality and rotational equivariance, we employ localized, atom-centered auxiliary basis functions constructed from radial functions and real spherical harmonics:
$\varphi_{I\alpha}({\mathbf r}_I) = R_{I,nl}(r_I)Y_{lm}(\hat{\mathbf r}_I)$, 
where $\alpha \equiv (n, l, m)$ denotes the radial basis function index, angular momentum and magnetic quantum numbers, $r_I = \vert{}\mathbf r-\mathbf R_I\vert{}$ and $\hat{\mathbf r}_I = (\mathbf r-\mathbf R_I)/r_I$, with $\mathbf r$ denoting the spatial coordinate. Spatial locality is ensured by truncated Gaussian radial functions, while the $\mathrm{SO}(3)$-equivariance is enabled by spherical harmonics~\cite{Grisafi2018}. The detailed construction and parameterization of the auxiliary basis are provided in the Supplemental Section~1~\cite{SupplementalMaterial}.

The RI approach substantially reduces the dimensionality of the KS potential while maintaining high accuracy.
Across benchmark structures containing elements from the first four periods, the mean absolute error in reconstructed DFT Hamiltonian matrix elements remains below $10~\mu\mathrm{eV}$ for all tested elements (Supplemental Fig.~S1)~\cite{SupplementalMaterial,Bosoni2024}.
The resulting RI coefficients thus provide a compact and accurate representation of the KS potential for deep learning.

\begin{figure}[t]
\includegraphics[width=1.0\linewidth]{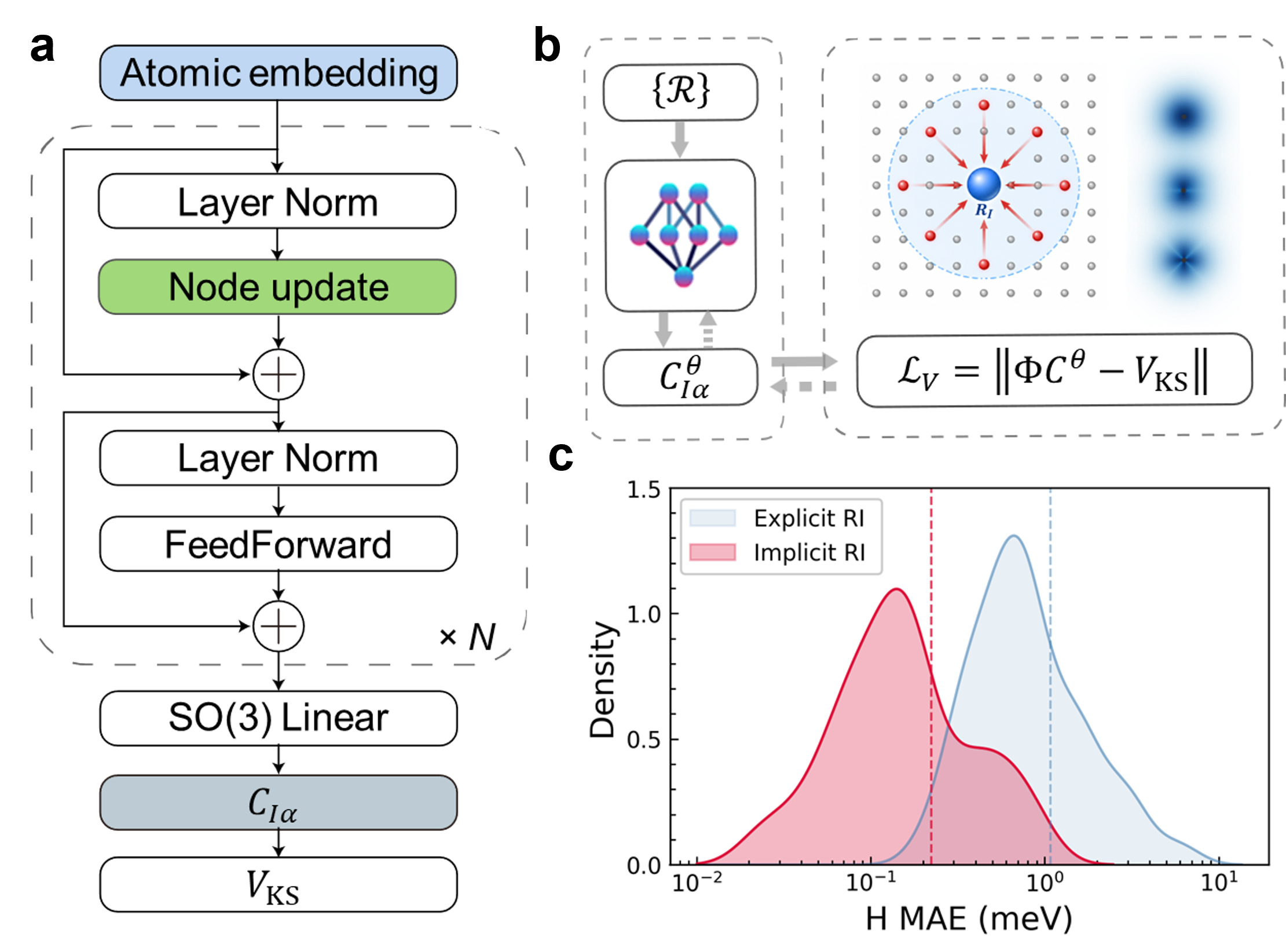}
\caption{Network architecture and representation learning strategy in DeepH-RI.
(a) Network architecture of DeepH-RI, which employs $N$ layers of $\mathrm{SO}(3)$-equivariant node updates and linearly maps the resulting features to expansion coefficients $C_{I\alpha}$.
(b) Implicit learning of resolution-of-identity (RI) coefficients, in which neural networks are used to predict $C_{I\alpha}^{\theta}$ for reconstructing $V_{\mathrm{KS}}^{\theta}$. The loss function $\mathcal L_V$ measures the mean absolute error between reconstructed $V_{\mathrm{KS}}^{\theta}$ and reference $V_{\mathrm{KS}}$.
(c) Accuracy comparison of explicit RI and implicit RI, which shows distributions of Hamiltonian mean absolute error (H MAE) on the Samara Carbon Allotrope Database test set. Dashed lines indicate the corresponding mean errors.
}
\label{fig2}
\end{figure}

Enabled by this compact representation, we introduce DeepH-RI, a deep-learning framework that extends the deep-learning DFT Hamiltonian (DeepH) approach~\cite{deeph2022} to the prediction of KS potential in the RI representation.
DeepH-RI predicts the RI fitting coefficients $C_{I\alpha}$, from which $V_{\mathrm{KS}}(\mathbf{r})$ can be reconstructed (Fig.~\ref{fig1}(a)).
As the KS potential is a scalar field, the $\mathrm{SO}(3)$ transformation properties of the RI coefficients are determined by the angular momentum of the auxiliary basis functions.
Unlike the Hamiltonian matrix elements targeted by the original DeepH approach, the RI coefficients are associated with individual atoms rather than atom pairs, allowing the learning task to be formulated in terms of node features only.
Moreover, the grid-free RI representation eliminates the need to predict the KS potential on a dense real-space grid, substantially reducing the computational cost.
These advantages enable a simpler and more efficient neural-network architecture for DeepH-RI.

Deep-learning electronic-structure calculations are performed using the DeepH-pack software package~\cite{Li2026DeepHpack}. Within DeepH-RI, the input atomic structure is first embedded to node features.
These node features are iteratively updated through a few $\mathrm{SO}(3)$-equivariant residual message-passing blocks (Fig.~\ref{fig2}(a))~\cite{deeph22024,Liao2024EquiformerV2,passaro2023escn}.
The node features are then linearly projected onto the angular-momentum channels of the auxiliary basis to yield the RI expansion coefficients $C_{I\alpha}$.
DeepH-RI thus eliminates both the edge-feature updates employed in Hamiltonian learning architectures~\cite{deeph2022,deeph22024} and the explicit prediction at individual spatial grid points required by real-space approaches~\cite{Koker2024ChargE3Net,yuan2026deep}.
For comparable network configurations, these architectural simplifications substantially reduce the number of trainable parameters and memory consumption.

We next consider the training strategy for DeepH-RI.
A straightforward approach is to train the neural network directly on the fitted RI coefficients $C_{I\alpha}$, termed explicit RI.
However, constructing reliable training labels involves an inherent trade-off between representation accuracy and numerical stability.
While a large auxiliary basis set is desirable for accurately representing the KS potential, near-linear dependencies among the auxiliary basis functions lead to an ill-conditioned fitting problem.
Consequently, even small variations in atomic geometry can induce large fluctuations in the fitted coefficients $C_{I\alpha}$, posing significant challenges for deep learning (Supplemental Section~2)~\cite{SupplementalMaterial}.

To circumvent this difficulty, we propose an alternative training strategy, termed ``implicit RI'', in which the loss function is defined directly on the KS potential (Fig.~\ref{fig2}(b)). 
Similar strategies have also been employed in density-fitting-based machine learning of electron densities to mitigate numerical instabilities~\cite{Grisafi2019Density,Lewis2021SALTED,Rackers2023Density,fu2024recipe}.
At each training step, the predicted RI coefficients $C_{I\alpha}^\theta$ are used to reconstruct $V_{\mathrm{KS}}(\mathbf{r})$ at a randomly sampled set of spatial points $\{\mathbf{r}_g\}$, where the loss is evaluated by comparing to $V_{\mathrm{KS}}$ labels.
By constraining the reconstructed KS potential rather than individual RI coefficients, implicit RI naturally suppresses the contributions to the loss from coefficient variations along nearly linearly dependent directions, as such variations have little effect on $V_{\mathrm{KS}}$.
This relaxes the numerical conditioning requirements, allowing the use of larger auxiliary basis sets for accurate representation of the KS potential.

We first evaluate the accuracy of DeepH-RI and the advantages of implicit RI in proof-of-principle studies.
Following our prior work~\cite{yuan2026deep}, we learn the smoother potential $\Delta V_{\text{KS}}=V_{\text{KS}}-V_{\text{NA}}$, where $V_{\text{NA}}$ is the neutral-atom (NA) potential, a sum of atom-centered, spherically symmetric potentials independent of the self-consistent iterations~\cite{Soler2002SIESTA}.
We consider the Samara Carbon Allotrope Database (SACADA)~\cite{SACADA2016}, which encompasses diverse carbon bonding configurations and electronic structures ranging from metallic to insulating.
DeepH-RI achieves a Hamiltonian MAE of $0.22~\mathrm{meV}$, approximately fivefold lower than that obtained with explicit RI coefficient regression (Fig.~\ref{fig2}(c)).
This accuracy also surpasses previously reported Hamiltonian-learning models on the same dataset, which exhibit test-set MAEs of approximately $1~\mathrm{meV}$~\cite{Wang2024deephumm}.
We further evaluate DeepH-RI on SiC datasets featuring geometric perturbations, Si/C substitutions, and different crystal polymorphs, consistently achieving Hamiltonian MAEs below $0.1~\mathrm{meV}$ and generalizing to unseen polymorphs (Supplemental Section~3)~\cite{SupplementalMaterial}.

\begin{figure}[t]
\includegraphics[width=1.0\linewidth]{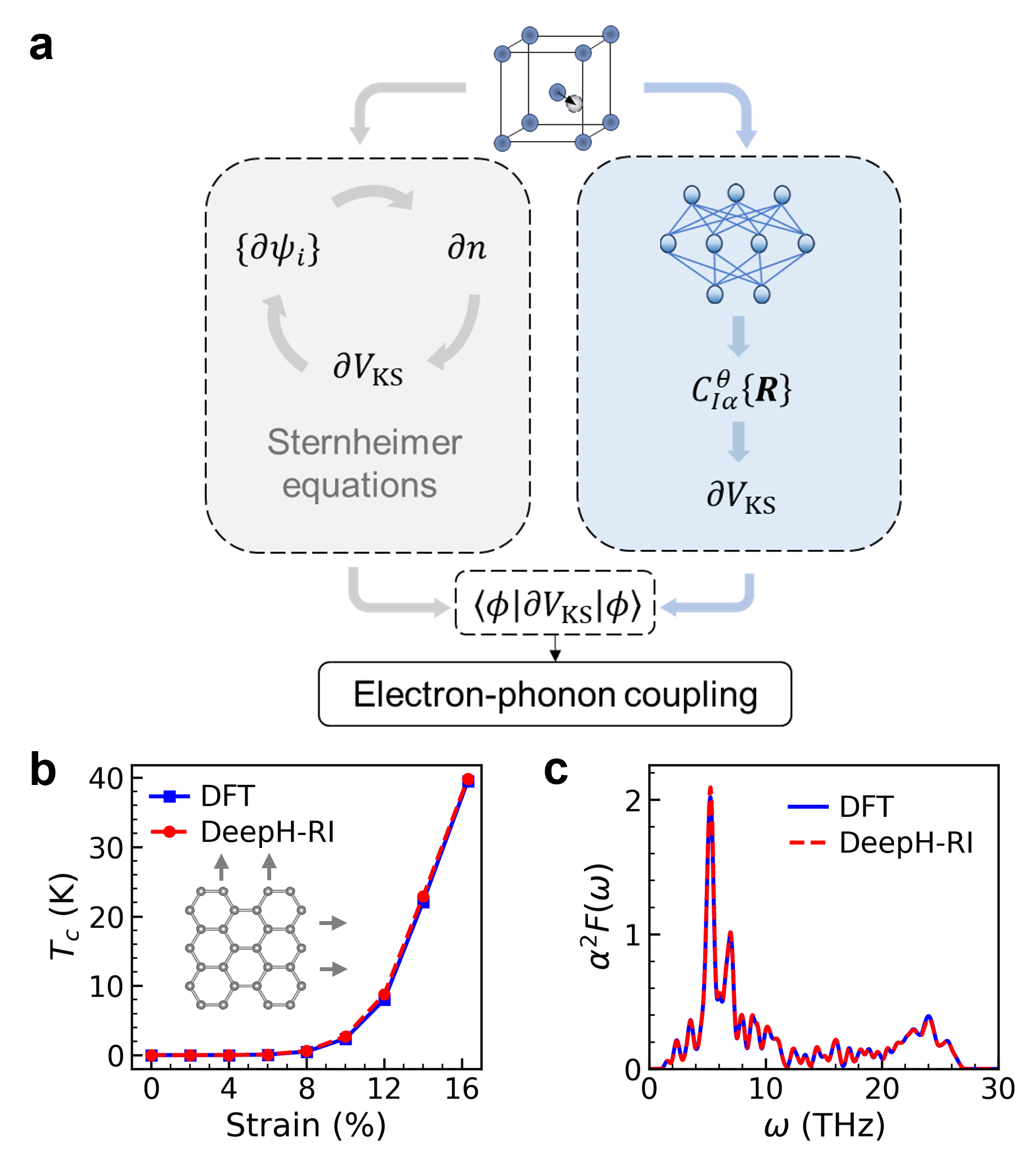}
\caption{Electron-phonon coupling calculations using DeepH-RI.
(a) Schematic workflow for computing the electron-phonon coupling matrix
$\langle\phi|\partial V_{\mathrm{KS}}|\phi\rangle$
in DeepH-RI.
The predicted resolution-of-identity (RI) coefficients are used to reconstruct the real-space
Kohn-Sham (KS) potential, whose response is then evaluated to obtain the
electron-phonon coupling matrix elements without solving
the Sternheimer equations.
(b) Superconducting critical temperature $T_c$ of biaxially strained, hole-doped graphene as a function of tensile strain, showing close agreement between DeepH-RI and reference DFT results.
(c) Eliashberg spectral function $\alpha^2F(\omega)$ at $16\%$ biaxial tensile strain, calculated using DFT and DeepH-RI.
}
\label{fig3}
\end{figure}

\begin{figure*}
\includegraphics[width=1.0\linewidth]{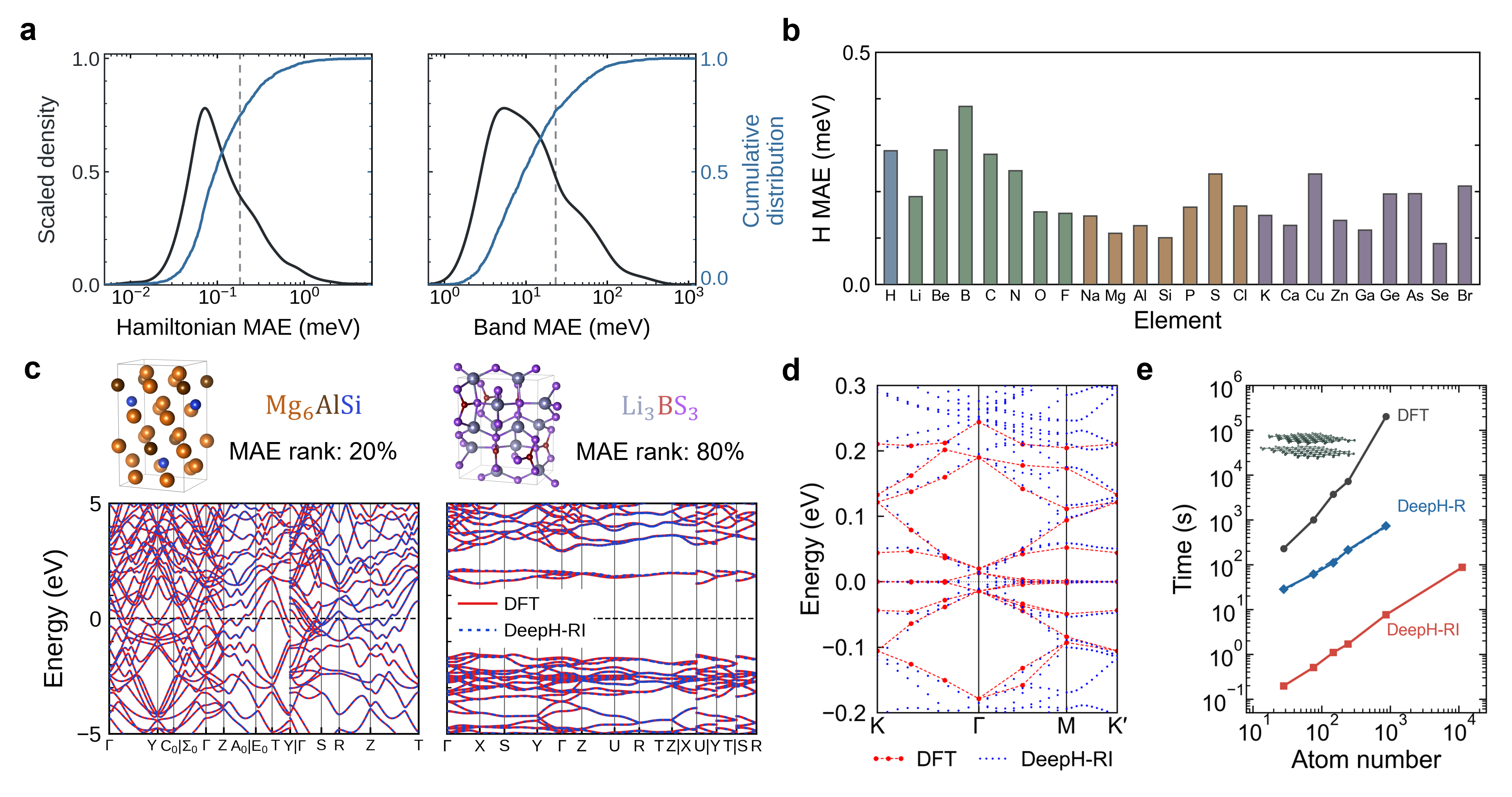}
\caption{Performance of DeepH-RI on the universal materials model.
(a) Distributions of the structure-wise Hamiltonian and band mean absolute error (MAE) for 1,734 test structures. Dashed lines indicate the mean values.
(b) Mean Hamiltonian MAE for test structures containing each element.
(c) DFT (red) and DeepH-RI (blue dashed) band structures for two representative test structures: $\mathrm{Mg_{6}AlSi}$ (mp-1023285) and $\mathrm{Li_{3}BS_{3}}$ (mp-5614), selected near the 20th and 80th percentiles of the structure-wise Hamiltonian MAE distribution, respectively.
(d) Band structures of unrelaxed magic-angle twisted bilayer graphene  (with twist angle $\theta=1.085^\circ$ and 11,164 atoms per cell) computed by DeepH-RI (blue dots) and DFT (red dashed lines)~\cite{Lucignano2019Corrugation}.
(e) Computational time to obtain the real-space Kohn-Sham potential for systems of varying sizes using DFT, the grid-based learning approach (DeepH-R)~\cite{yuan2026deep}, and DeepH-RI. DFT calculations use two 64-core CPU nodes, while DeepH-R and DeepH-RI use an NVIDIA RTX 4090 GPU.
}
\label{fig4}
\end{figure*}

Beyond static electronic structures, DeepH-RI also extends to electronic-structure response properties, as demonstrated by its prediction of electron-phonon coupling (EPC) based on density functional perturbation theory.
EPC matrix elements are evaluated directly from the atomic-displacement response of the reconstructed KS potential (Fig.~\ref{fig3}(a)), avoiding the Pulay corrections associated with the moving atomic-orbital basis in Hamiltonian-based approaches~\cite{Li2024DLDFPT}.
We apply DeepH-RI to heavily hole-doped graphene under biaxial tensile strain, where strain strongly modifies the electronic structure and EPC strength~\cite{Si2013}.
Going beyond previous proof-of-principle studies at a single strain~\cite{Li2024DLDFPT,yuan2026deep}, we investigate the ability of DeepH-RI to generalize across different strains.
We train DeepH-RI on 800 configurations of $5\times5$ hole-doped graphene supercells, spanning biaxial strains from $0$ to $16.5\%$ and atomic displacements up to $0.1$~\AA.
We then evaluate the EPC of atomic structures at different strain levels.
DeepH-RI accurately reproduces the strong strain dependence of the superconducting critical temperature $T_c$ across the entire strain range (Fig.~\ref{fig3}(b)), including its rapid increase to $38.9~\mathrm{K}$ at $16\%$ strain, in close agreement with the DFT reference of $38.4~\mathrm{K}$ (McMillan-Allen-Dynes formula~\cite{AllenDynes1975}, $\mu^*=0.1$).
This agreement extends to other EPC quantities including the Eliashberg spectral functions (Fig.~\ref{fig3}(c)) and phonon linewidths (Supplemental Section~4)~\cite{SupplementalMaterial}.
These results demonstrate the robustness of DeepH-RI in describing strain-dependent EPC and superconductivity over a wide range of superconducting $T_c$.

Finally, we assess DeepH-RI on the challenging task of universal materials modeling, which aims to describe electronic structures across diverse chemical compositions and crystal structures within a unified framework. 
We train DeepH-RI on a dataset containing elements across the first four periods~\cite{Wang2024deephumm}, with details presented in the Supplemental Material (Supplemental Section~5)~\cite{SupplementalMaterial}.
On the test set, DeepH-RI achieves an overall structure-averaged Hamiltonian MAE of $0.18~\mathrm{meV}$ (Fig.~\ref{fig4}(a)), compared with $0.29~\mathrm{meV}$ for the real-space grid-based KS potential learning approach and $2.20~\mathrm{meV}$ for the universal model based on direct Hamiltonian learning in an atomic-orbital basis~\cite{yuan2026deep,Wang2024deephumm}.
DeepH-RI also achieves substantially lower inference costs than the grid-based approach (Supplemental Section~5)~\cite{SupplementalMaterial}.
The Hamiltonian MAEs averaged over test structures containing each element remain below $0.4~\mathrm{meV}$ across all elements considered (Fig.~\ref{fig4}(b)). 
The accuracy is also reflected in other physical properties, with an average band MAE of $23.4~\mathrm{meV}$ across the test set (Fig.~\ref{fig4}(a)) and a total-energy MAE of $6.52~\mathrm{meV/atom}$ (Supplemental Fig.~S7)~\cite{SupplementalMaterial}.
Representative systems with diverse chemical compositions and both metallic and insulating electronic structures show close agreement between the predicted and DFT band structures (Fig.~\ref{fig4}(c)).

To assess both the zero-shot generalization and computational scaling of DeepH-RI, we apply the universal model to twisted bilayer graphene (TBG) structures with different twist angles, none of which are included in the training dataset.
The predicted band structures agree with DFT results across these structures (Supplemental Fig.~S8)~\cite{SupplementalMaterial}.
For magic-angle TBG with twist index $(31,30)$, a twist angle of $1.08^\circ$, and 11,164 carbon atoms~\cite{Lucignano2019Corrugation}, DeepH-RI well reproduces the characteristic flat bands near the Fermi level (Fig.~\ref{fig4}(d)).
Moreover, DeepH-RI exhibits linear scaling of computational time with the number of atoms and reduces the time required for KS potential construction by more than two orders of magnitude compared with the real-space grid-based learning approach~\cite{yuan2026deep} (Fig.~\ref{fig4}(e)).
These results demonstrate that the compact RI representation enables DeepH-RI to achieve high prediction accuracy with substantially improved computational efficiency.

In summary, we have developed a compact physical RI representation of the real-space KS potential together with an implicit learning strategy based on KS potential reconstruction.
By embedding spatial locality and $\mathrm{SO}(3)$ equivariance into the auxiliary basis, this representation not only reduces the learning-target dimensionality but also provides a physically informed latent space better suited to neural-network learning.
Across diverse benchmarks, DeepH-RI achieves high accuracy and demonstrates strong generalization.
Notably, in universal materials modeling, DeepH-RI improves both prediction accuracy and efficiency relative to the grid-based KS potential learning approach.
More broadly, DeepH-RI method can be extended to other real-space electronic-structure learning tasks, providing a promising route toward general and scalable universal materials models.

\begin{acknowledgments}
We thank Zilong Yuan for useful discussions.
This work was supported by the National Key Basic Research and Development Program of China (Grant No. 2024YFA1409100), the Basic Science Center Project of NSFC (Grant No. 52388201), the National Natural Science Foundation of China (Grant Nos. 12334003, 12421004, 124B2072, 12642501, and 12361141826), the National Key Basic Research and Development Program of China (Grant No. 2023YFA1406400), Quantum Science and Technology---National Science and Technology Major Project (Grant No. 2023ZD0300500), Fundamental and Interdisciplinary Disciplines Breakthrough Plan of the Ministry of Education of China (Grant No. JYB2025XDXM408), the China Postdoctoral Science Foundation (Grant No. 2025M773367), ShanghaiTech AI4S Initiative SHTAI4S202504, Beijing Key Laboratory of Quantum AI, the funding from Suzhou National Laboratory (SK-1902-2026-004), and the Beijing Advanced Innovation Center for Future Chip (ICFC). Yang Li is funded by the Shuimu Tsinghua Scholar program. The calculations were performed at National Supercomputer Center in Tianjin using the Tianhe new generation supercomputer.
\end{acknowledgments}

\end{document}